\pdfoutput=1
\documentclass[preprint,12pt,authoryear]{elsarticle}

\usepackage{graphicx}
\usepackage{amsfonts}
\usepackage{amssymb}
\usepackage{amsmath}
\usepackage{amsbsy}
\usepackage{booktabs}
\usepackage{float}
\usepackage{hyperref}

\journal{Finance Research Letters}

\begin{document}

\begin{frontmatter}

\title{Factor loadings are linear in the rank}

\author[mc,vr]{Sebastien Valeyre}
\ead{svaleyre@machinacap.com}
\ead{sv@valeyreresearch.com}
\address[mc]{Machina Capital, 21 rue de la Banque, 75002 Paris, France}
\address[vr]{Valeyre Research, 114 rue d'Antibes, 06400 Cannes, France}

\begin{abstract}
Factor portfolios are often built with weights that are linear in the rank
of the stocks according to a characteristic. This is a convention, adopted for
its robustness to outliers. We show that it is also an empirical law. For
large US stocks over 2000--2024, the loadings on the factor associated with a
characteristic are measured, with no assumption on their shape, by principal
component analysis under constraint. For ten of fourteen characteristics,
including all the strongest ones, they are linear in the rank; the four that
depart from the law are the four weakest factors. We propose an interpretation
based on investors who sort stocks with no preferred quantile.
\end{abstract}


\end{frontmatter}

\section{Introduction}

How does the exposure of a stock to a factor depend on the characteristic that
defines this factor? The question is as old as factor models based on
characteristics \citep{Rosenberg74}, and it is answered in practice by a
convention. The
portfolios of \citet{Fama93} are long the top quantile of the stocks sorted by
a characteristic and short the bottom one. \citet{Asness13} and
\citet{Frazzini14} use instead weights that are proportional to the centred
rank of the stock, and \citet{Kelly19} transform each characteristic into the
same centred rank before using it to explain the factor loadings in their
instrumented principal component analysis (IPCA). In all these cases the rank
is chosen because it is insensitive to outliers, not because the loadings are
known to be linear in it.

The loadings have been measured as functions of the characteristics
themselves. \citet{Connor07} and \citet{Connor12} estimate, with
semiparametric methods, the functions that map characteristics into betas,
each characteristic having its own curve. On the scale of the normalised characteristic, the curves for
size and value are concave, and those for momentum and volatility are closer
to linear. A curve can be nonlinear in the characteristic and linear in its
rank, so that these results do not tell whether the convention is justified.

This letter reports a measurement that answers the question directly. It was
first made in a doctoral thesis \citep{Valeyre19these,Valeyre19}, on data
ending in 2018,
and has, to our knowledge, been neither taken up nor tested since; we repeat
it here on a sample extended to 2024. The loadings are measured as a function
of the rank, with no assumption on their shape. For ten of fourteen
characteristics, they are linear in the rank, with the same function for all
of them. We describe the measurement in plain terms
(Section~\ref{sec:method}), present the results (Section~\ref{sec:results})
and propose an interpretation that makes a testable prediction
(Section~\ref{sec:interpretation}).

\section{Measuring loadings by diagonalisation under constraint}
\label{sec:method}

The whole measurement relies on a single operation, used twice: the
diagonalisation of the correlation matrix under a constraint. An ordinary
principal component analysis looks for the portfolio of maximum variance among
all the portfolios, and the result, an eigenvector, is hard to interpret
beyond the market mode. A principal component analysis under constraint looks
for the portfolio of maximum variance among those that satisfy a condition
chosen in advance. It is equivalent to the \textit{projected principal
component analysis} of \citet{Fan16}: constraining the portfolios to a
subspace is the same as projecting the returns onto this subspace before
diagonalising. When the subspace is spanned by portfolios built from
characteristics, this is also the static case of the IPCA of \citet{Kelly19}.
The same operation is the central step of the Maximum Variance estimator of
\citet{Valeyre2026MaxVar}, which uses predefined groups of assets to clean
the eigenvectors of a correlation matrix; the present measurement can be read
as the case where the groups are the quantiles of a characteristic.

Two constraints are used here.

\paragraph{The portfolio is a combination of ten quantile portfolios} For a
given characteristic, the stocks are sorted and grouped into ten quantiles of
equal size. Each quantile defines a portfolio, in which the stocks are
weighted by the inverse of their volatility. The portfolios that are allowed
are the combinations of these ten quantile portfolios, so that a portfolio is
described by ten numbers, one per quantile. Two stocks of the same quantile
are treated alike, which removes most of the noise of the individual stocks;
nothing is assumed about how the ten numbers vary from one quantile to the
next.

\paragraph{The portfolio is market neutral} The portfolio must have no
exposure to the market index, so that the dominant eigenvector of the
correlation matrix, which is common to all the characteristics, is set aside.

Among the portfolios that satisfy both constraints, the one of maximum
variance, for a given norm of its weights, is the first constrained
eigenvector. Its ten weights are the
quantity of interest. In a model where the returns are driven by the market
and by one factor attached to the characteristic, the market-neutral portfolio
of maximum variance has weights proportional to the loadings of the stocks on
this factor, divided by their volatility. Reading the ten weights is therefore
reading the loadings of the ten quantiles. We denote them by
$\mathfrak{B}(\mathfrak{q})$, $\mathfrak{q}=1,\ldots,10$.

\paragraph{Factor correlation level} The quantity that is maximised is the
\emph{factor correlation level} (FCL) of a portfolio $\pmb{\omega}$, defined
by \citet{Valeyre19} as
\begin{equation}
\label{eq:FCL}
\lambda\left(\pmb{\omega}\right) =
\frac{\pmb{\omega}^{\mathrm{T}}\,\boldsymbol{H}\,\pmb{\omega}}
{\pmb{\omega}^{\mathrm{T}}\,\pmb{\varGamma}\,\pmb{\omega}} ,
\end{equation}
where $\boldsymbol{H}$ is the covariance matrix of the returns and
$\pmb{\varGamma}$ the diagonal matrix of their variances, so that the
correlation matrix is $\boldsymbol{C}=\pmb{\varGamma}^{-1/2}\boldsymbol{H}\,
\pmb{\varGamma}^{-1/2}$. Once $\sqrt{\pmb{\varGamma}}\,\pmb{\omega}$ is chosen
to be an eigenvector of the correlation matrix, the FCL is equal to the
corresponding eigenvalue. Otherwise it can be interpreted as the weighted
average of the eigenvalues of $\boldsymbol{C}$, with the weights given by the
squares of the projections of the eigenvectors on $\pmb{\omega}$: if $\ell_i$
are the eigenvalues of $\boldsymbol{C}$ and $a_i$ these projections,
$\lambda(\pmb{\omega})=\sum_i a_i^2\,\ell_i$ with $\sum_i a_i^2=1$. The FCL is
thus the equivalent of an eigenvalue for a portfolio that is not an
eigenvector: it is equal to $1$ for uncorrelated stocks and measures the
strength of the common factor carried by the portfolio. It is also related to
the explanatory power of the factor: when the specific risk is neglected, the
FCL divided by the number of stocks is approximately the average $R^2$ of the
regression of the normalised returns of the stocks on the factor, i.e., the
average squared correlation between the stocks and the factor. The first
constrained eigenvector is the portfolio that maximises the FCL under the two
constraints, and its FCL is the first constrained eigenvalue.

The important point is that the shape of $\mathfrak{B}$ is an output. The
long--short portfolio of \citet{Fama93} is one of the allowed combinations,
with weights $-1$ on the two lowest quantiles, $+1$ on the two highest and $0$
elsewhere. A linear function of the quantile is another one. Convex, concave
or non-monotonic shapes are allowed as well. The data choose.

The covariance and overlap matrices of the ten quantile portfolios are
estimated from daily returns, normalised and averaged over the sample, and
the market neutrality is imposed as a linear constraint on the eigenvector.
The portfolios are rebuilt every day from the current ranks and
volatilities, so that the composition of the quantiles follows the
characteristic. In \citet{Valeyre19}, a second pass, in which the
constrained eigenvectors are themselves used as portfolios and diagonalised
again, changed the results only marginally; it is not repeated here. The
procedure is detailed in \ref{app:method}; the original formulation is in
\citet{Valeyre19}.

\section{Results}
\label{sec:results}

The universe consists of about 500 large US stocks, with daily returns from
7~August 2000 to 11~July 2024, i.e., close to six thousand trading days.
The sample extends by six years the one of \citet{Valeyre19}, which ended in
2018, and it includes the year 2020, during which the risk of large
US stocks came mostly from market-neutral factors rather than from the market
mode. Fourteen characteristics are considered (Table~\ref{tab:fcl}); their
definitions are given in \ref{app:chars}.

\begin{figure}[!htb]
\begin{center}
\includegraphics[width=0.58\textwidth]{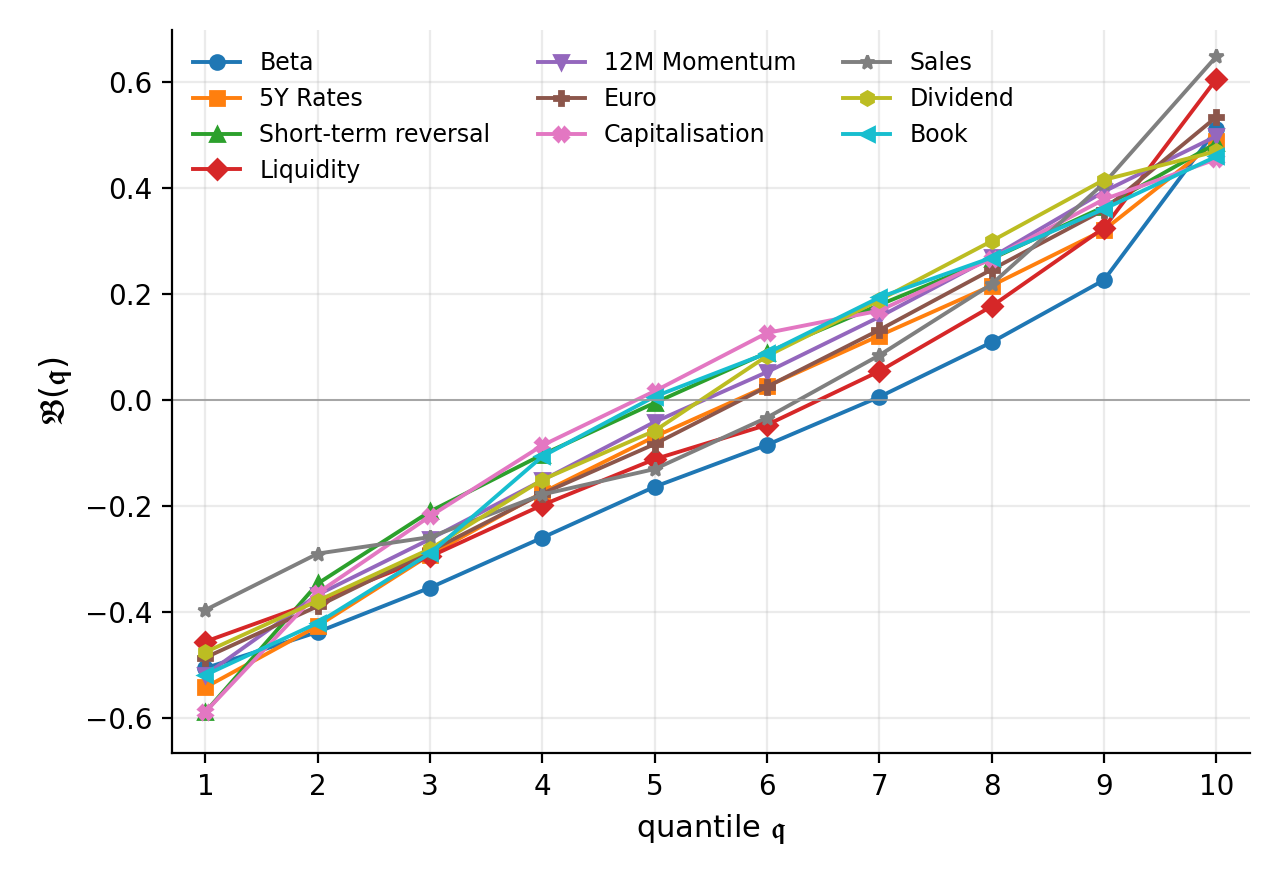}\\[1mm]
\includegraphics[width=0.545\textwidth]{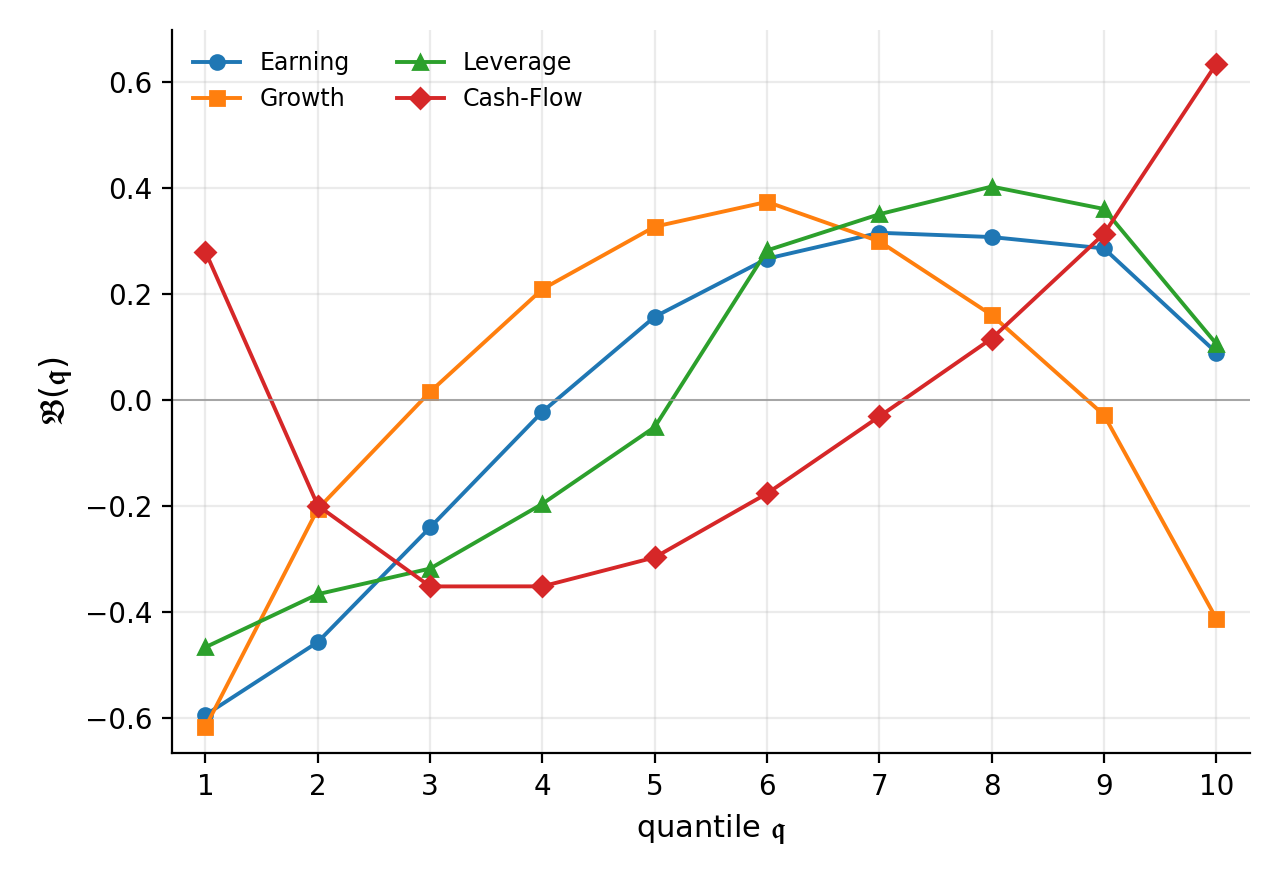}
\end{center}
\caption{Loadings $\mathfrak{B}(\mathfrak{q})$ of the ten quantile
portfolios, measured as the weights of the first market-neutral constrained
eigenvector, as a function of the quantile $\mathfrak{q}$ of the
characteristic, over 2000--2024. Top: the ten characteristics for which the
loadings are linear in the rank. Bottom: the remaining four. The
normalisation is the same for all the characteristics.}
\label{fig:loadings}
\end{figure}

Figure~\ref{fig:loadings} shows the result. For ten characteristics (top
panel), the ten points are aligned, from about $-1/2$ for the first quantile to
$+1/2$ for the last one, and the ten lines are nearly superimposed. The
departures from the line are located at the extreme quantiles and do not
exceed $0.15$; the beta, whose loadings lie slightly below the line over the
upper deciles, is the characteristic farthest from it. With $Q$
quantiles, the loadings are well described by
$\mathfrak{B}(\mathfrak{q})=(\mathfrak{q}-1)/(Q-1)-1/2$. Extended from the
quantiles to the individual stocks, this gives the sensitivity of stock $i$ to
the factor as $\Sigma_i\,B(q_i)$, where $\Sigma_i$ is the volatility of the
stock, $q_i$ its rank among the $N$ stocks according to the characteristic,
and
\begin{equation}
\label{eq:rank}
B(q) = \frac{q-1}{N-1} - \frac{1}{2} .
\end{equation}
Once the volatility is factored out, the loadings are thus linear in the rank,
i.e., uniformly distributed among the stocks. This was not expected. Most
characteristics are approximately Gaussian in the cross-section, and loadings
proportional to the characteristic would be much larger, in absolute value,
for the extreme quantiles than Eq.~(\ref{eq:rank}) implies. The same function
describes characteristics as different as the capitalisation, the momentum,
the beta and the sensitivity to interest rates.

\begin{table}[!htb]
\centering
\small
\begin{tabular}{lcc@{\hspace{10mm}}lcc}
\toprule
Characteristic & FCL & Linear & Characteristic & FCL & Linear \\
\midrule
Beta                 & 15.27 & yes & Sales                & 4.52 & yes \\
5Y Rates             & 11.95 & yes & Dividend             & 3.68 & yes \\
Short-term reversal  & 9.74 & yes & Book                 & 3.38 & yes \\
Liquidity            & 8.03 & yes & Earning              & 2.91 & no  \\
12M Momentum         & 7.66 & yes & Growth               & 2.73 & no  \\
Euro                 & 7.42 & yes & Leverage             & 2.53 & no  \\
Capitalisation       & 5.79 & yes & Cash-Flow            & 2.38 & no  \\
\bottomrule
\end{tabular}
\caption{The fourteen characteristics, ranked by the strength of the
associated factor. The strength is measured by the factor correlation level
(FCL, Eq.~(\ref{eq:FCL})) of the rank-linear market-neutral portfolio. The last column indicates whether the
measured loadings follow Eq.~(\ref{eq:rank}). Sample: 7~August 2000 to
11~July 2024.}
\label{tab:fcl}
\end{table}

The four other characteristics (bottom panel) do not follow the law, and
their loadings are not even monotonic in the quantile: the curve is
hump-shaped for the growth; it saturates or turns over at the top quantiles
for the earnings yield and the leverage; and for the cash yield the first
quantile, which contains the stocks with negative free cash flow, has a
loading far above the line.

Table~\ref{tab:fcl} relates the two groups to the strength of the factors,
and the relation is now exact: the law holds for the ten strongest factors,
and the four that depart from it are the four weakest, with an FCL of at
most $3$. \citet{Valeyre19} attribute these departures to the measurement:
when the factor is weak, the first constrained eigenvector is no longer
guaranteed to be the one associated with the characteristic, and a
non-monotonic shape is the signature of a mixture with other factors. Two
differences with the sample ending in 2018 are worth noting. The FCL of
every factor is roughly twice as large, from $6.4$ to $15.3$ for the beta for
instance, because the year 2020 is now included; and the dividend yield,
which was the only strong factor departing from the law over 2000--2018, now
follows it. Three of the four weak factors, the growth, the earnings yield
and the cash yield, are built on accounting figures that change at each
quarterly report, and the growth is itself a one-year difference of such
figures (\ref{app:chars}); the ranking they induce is therefore less stable
than those of the price-based characteristics, and the factor is weaker
(see Section~\ref{sec:interpretation}).

\section{An interpretation}
\label{sec:interpretation}

Why would loadings be linear in the rank, whatever the characteristic? A
possible answer is that investors who follow a style do not use the value of a
characteristic, but the ordering of the stocks. A typical style portfolio is
long the fraction $\theta$ of the stocks with the highest values of the
characteristic and short the fraction $\theta$ with the lowest ones. If the
factor is driven by the flows into and out of such portfolios, as in the
style-investing model of \citet{Barberis03}, the sensitivity of a stock is
proportional to the net number of portfolios that hold it. For a stock of
normalised rank $u=(q-1)/(N-1)$ and cut-offs $\theta$ uniformly distributed
between $0$ and $1/2$, i.e., without any preferred value,
\begin{equation}
\label{eq:quantiles}
\int_0^{1/2}\Bigl[{\bf 1}_{\{u>1-\theta\}}-{\bf 1}_{\{u<\theta\}}\Bigr]\,
\mathrm{d}\theta = u-\frac{1}{2} ,
\end{equation}
which is exactly Eq.~(\ref{eq:rank}). In this reading, the linearity reflects
the absence of a preferred quantile among investors, and the universality
follows from the fact that the argument involves only the sorting procedure,
and neither the nature of the characteristic nor its distribution.

Two qualifications are in order. First, the absence of a preferred quantile
must hold for the aggregate weight placed on each cut-off, and not only for
the number of investors: if those who trade the extreme deciles manage more
capital, or take larger positions per stock because their portfolios contain
fewer names, the exposure is no longer linear. Second, the argument gives
holdings as a function of the rank; to obtain the same shape for the
sensitivities of the returns, the flows into a style must also move the prices
in proportion to these holdings, once the volatility is taken into account.

The interpretation makes a prediction: when a specific cut-off dominates, the
loadings should change visibly around it, for instance around the 10th and
90th percentiles for portfolios built on deciles. The top panel of
Fig.~\ref{fig:loadings} shows no such break for the ten strong factors, and
the small departures at the extreme quantiles are the only trace of a
preferred cut-off. The four characteristics of the bottom panel do not test
the prediction, since their loadings are not monotonic and their factors are
the weakest; the extreme quantiles of these characteristics also contain
specific populations, such as the stocks with negative cash flows or
earnings, whose returns need not follow the ordering. A measurement with more than ten
quantiles, on other universes, would discriminate between these
explanations.

The interpretation also suggests why the growth, the earnings yield and the
cash yield are the weakest factors. In the reading above, a factor is strong
when many investors sort the stocks by the same characteristic; this requires
the characteristic to be defined in the same way by all of them. The beta,
the capitalisation, the momentum, the reversal, the liquidity and the
sensitivities to rates and to the euro are computed from prices, with few
degrees of freedom in their definition. The earnings, the cash flows and
their growth are accounting figures which change at each quarterly report,
can be negative, and admit many variants (trailing or forward, reported or
adjusted, over one year or several). Investors who follow a ``value'' or
``quality'' style are then unlikely to use the same figures, and their
holdings do not add up to a single ranking: the flows are spread over
several nearby factors, each of which is weak. The leverage, the fourth weak
factor, is also an accounting ratio, with the same ambiguities.

\section{Conclusion}

Weights that are linear in the rank are not only a robust convention. For most
characteristics of large US stocks over 2000--2024, and for all the strongest
ones, they reproduce the loadings that are measured when the shape of the loadings
is left free: the rank-weighted portfolio is then the market-neutral portfolio
that captures the most variance for a given characteristic. The result
supports the use of centred ranks in factor portfolios and in instrumented
factor models, and it is compatible with characteristic-beta curves that are
nonlinear in the characteristic.

The measurement has clear limits: one universe, ten quantiles, and four
characteristics out of fourteen, the weakest ones, that do not follow the law.
Its stability between the sample ending in 2018 and the present one is a
first sign of robustness, but it has not been replicated on other universes.
The interpretation proposed here gives a reason to do so, since it predicts
where the departures from the law should be found.


\appendix

\section{Measurement of the loadings}
\label{app:method}

\paragraph{Quantile portfolios} On each trading day $t$, the stocks that are
eligible (quoting, with a beta between $0$ and $5$, and with a value of the
characteristic) are ranked according to the characteristic. The ranks are
computed within each of six sector clusters and pooled, so that each decile
contains stocks of all the clusters in the same proportions and the quantile
portfolios carry no sector bet. The clusters are the same as in \citet{Valeyre19}: they group the GICS
industries into six families (energy and materials; capital goods;
transport, services and consumer discretionary; staples, health care,
telecommunications and utilities; financials and real estate; information
technology), and are listed industry by industry in that reference. Decile $\mathfrak{q}$ contains the stocks
whose normalised rank lies in $[(\mathfrak{q}-1)/10,\mathfrak{q}/10)$. Its
portfolio $\boldsymbol{w}_{\mathfrak{q}}(t)$ invests in each of its stocks
$i$ a dollar amount proportional to $1/\Sigma_i(t)$, where $\Sigma_i(t)$ is
the volatility of the stock on that day, whose square is an exponential
moving average (EMA) of the squared daily returns $r_i(t)$ with a period of
$40$ days,
\begin{equation}
\label{eq:ema_vol}
\Sigma_i^2(t)=\left(1-\frac{1}{40}\right)\Sigma_i^2(t-1)+\frac{1}{40}\,r_i(t)^2 ,
\end{equation}
and is normalised to a gross investment of $1$. Let $\boldsymbol{W}(t)$ be the $N\times 10$ matrix
whose columns are these ten portfolios.

\paragraph{Matrices of the quantile portfolios} Let $\boldsymbol{H}(t)$ be
the $N\times N$ covariance matrix of the daily returns of the stocks on day
$t$, estimated with an EMA of the same period,
\begin{equation}
\label{eq:ema_cov}
H_{ij}(t)=\left(1-\frac{1}{40}\right)H_{ij}(t-1)+\frac{1}{40}\,r_i(t)\,r_j(t) ,
\end{equation}
and $\pmb{\varGamma}(t)$ its diagonal, so that
$\varGamma_{ii}(t)=\Sigma_i^2(t)$. The $10\times 10$ covariance and overlap matrices of the quantile
portfolios are
\begin{equation}
\boldsymbol{h}_{\mathfrak{q}}(t)=\boldsymbol{W}(t)^{\mathrm{T}}\boldsymbol{H}(t)\,\boldsymbol{W}(t) ,
\qquad
\boldsymbol{g}_{\mathfrak{q}}(t)=\boldsymbol{W}(t)^{\mathrm{T}}\pmb{\varGamma}(t)\,\boldsymbol{W}(t) ,
\end{equation}
the second one being the matrix of the overlaps between the positions of the
portfolios, weighted by the variances of the stocks; it is what the
denominator of Eq.~(\ref{eq:FCL}) becomes for a combination of the quantile
portfolios. Both are normalised by the diagonal of the overlap matrix,
\begin{equation}
\bar h_{\mathfrak{q}\mathfrak{q}'}(t)=\frac{h_{\mathfrak{q}\mathfrak{q}'}(t)}
{\sqrt{g_{\mathfrak{q}\mathfrak{q}}(t)\,g_{\mathfrak{q}'\mathfrak{q}'}(t)}} ,
\qquad
\bar g_{\mathfrak{q}\mathfrak{q}'}(t)=\frac{g_{\mathfrak{q}\mathfrak{q}'}(t)}
{\sqrt{g_{\mathfrak{q}\mathfrak{q}}(t)\,g_{\mathfrak{q}'\mathfrak{q}'}(t)}} ,
\end{equation}
so that $\bar g_{\mathfrak{q}\mathfrak{q}}=1$ and $\bar h_{\mathfrak{q}\mathfrak{q}}(t)$
is the FCL of decile $\mathfrak{q}$ on day $t$. No further smoothing is
applied to $\boldsymbol{h}_{\mathfrak{q}}$ and $\boldsymbol{g}_{\mathfrak{q}}$:
the only EMA is the one of Eq.~(\ref{eq:ema_cov}) on the stock returns, and
the positions $\boldsymbol{W}(t)$ enter with their value of the day. The
beta of each decile,
$\beta_{\mathfrak{q}}(t)=\sum_i w_{\mathfrak{q}i}(t)\,\beta_i(t)$, is computed
with the same weights. These quantities are then averaged over the sample,
\begin{equation}
\bar{\boldsymbol{h}}=\langle \bar{\boldsymbol{h}}_{\mathfrak{q}}(t)\rangle_t ,
\qquad
\bar{\boldsymbol{g}}=\langle \bar{\boldsymbol{g}}_{\mathfrak{q}}(t)\rangle_t ,
\qquad
\bar{\pmb{\beta}}=\langle \pmb{\beta}_{\mathfrak{q}}(t)\rangle_t ,
\end{equation}
the average running from 7~August 2000 to 11~July 2024, the days before that
date being used only to initialise the EMAs.

\paragraph{Constrained diagonalisation} A portfolio of the quantile
portfolios is a vector $\boldsymbol{a}$ of ten weights. Its FCL is
$\boldsymbol{a}^{\mathrm{T}}\bar{\boldsymbol{h}}\,\boldsymbol{a}/
\boldsymbol{a}^{\mathrm{T}}\bar{\boldsymbol{g}}\,\boldsymbol{a}$, and it is
market neutral when $\bar{\pmb{\beta}}^{\mathrm{T}}\boldsymbol{a}=0$. The
first constrained eigenvector is the solution of
\begin{equation}
\label{eq:constrained}
\max_{\boldsymbol{a}}\;
\frac{\boldsymbol{a}^{\mathrm{T}}\bar{\boldsymbol{h}}\,\boldsymbol{a}}
{\boldsymbol{a}^{\mathrm{T}}\bar{\boldsymbol{g}}\,\boldsymbol{a}}
\qquad\text{subject to}\qquad
\bar{\pmb{\beta}}^{\mathrm{T}}\boldsymbol{a}=0 .
\end{equation}
With $\boldsymbol{b}=\bar{\boldsymbol{g}}^{1/2}\boldsymbol{a}$,
$\tilde{\boldsymbol{C}}=\bar{\boldsymbol{g}}^{-1/2}\bar{\boldsymbol{h}}\,\bar{\boldsymbol{g}}^{-1/2}$
and $\tilde{\pmb{\beta}}=\bar{\boldsymbol{g}}^{-1/2}\bar{\pmb{\beta}}$, the
problem becomes the maximisation of
$\boldsymbol{b}^{\mathrm{T}}\tilde{\boldsymbol{C}}\boldsymbol{b}$ over the
unit vectors orthogonal to $\tilde{\pmb{\beta}}$. Its solution is the
leading eigenvector of
$\boldsymbol{P}\tilde{\boldsymbol{C}}\boldsymbol{P}$, where
$\boldsymbol{P}=\boldsymbol{I}-\tilde{\pmb{\beta}}\tilde{\pmb{\beta}}^{\mathrm{T}}/
\tilde{\pmb{\beta}}^{\mathrm{T}}\tilde{\pmb{\beta}}$ is the projector onto
the market-neutral subspace, and the corresponding eigenvalue is the first
constrained eigenvalue, i.e., the FCL reported in Table~\ref{tab:fcl}. The
loadings of Fig.~\ref{fig:loadings} are
$\mathfrak{B}(\mathfrak{q})=a_{\mathfrak{q}}$ with
$\boldsymbol{a}=\bar{\boldsymbol{g}}^{-1/2}\boldsymbol{b}$, normalised to a
unit norm and to a positive slope. Since the stocks of a decile are weighted
by $1/\Sigma_i$ inside the portfolio, a loading $a_{\mathfrak{q}}$ on the
decile corresponds to a sensitivity $\Sigma_i\,a_{\mathfrak{q}}$ of the
return of stock $i$, which is the form $\Sigma_i\,B(q_i)$ of
Section~\ref{sec:results}.

\section{The characteristics}
\label{app:chars}

Table~\ref{tab:chars} defines the fourteen characteristics as they are
computed in the present measurement; they are those of \citet{Valeyre19},
where references to the literature on each of them are given. Prices,
volumes and shares outstanding are daily. The accounting figures are the
quarterly figures of the companies (dividends per share, debt to equity, sales, book
value, free cash flow, net income), used with a one-day lag from their
publication and held constant until the next report; the ``price'' ratios
divide them by the capitalisation of the day. All moving averages are
exponential (EMA) and are written with their period. Since the loadings of
Fig.~\ref{fig:loadings} are normalised to a positive slope, the direction
of the sort (long high or long low) plays no role here.

\begin{table}[H]
\centering
\small
\begin{tabular}{lp{0.70\textwidth}}
\toprule
Characteristic & Definition \\
\midrule
Beta & Slope of the daily return on the daily return of the S\&P~500, both
estimated with an EMA of period 90 days (covariance over variance of the
index). \\
5Y Rates & Sensitivity to interest rates: EMA of period 200 days of the
product of the 5-day moving average of the stock return and of the 5-day
moving average of the change of the 5-year US Treasury yield. \\
Short-term reversal & EMA of period 25 days of the daily log returns. \\
Liquidity & Share turnover: EMA of period 5 days of the daily traded volume,
divided by the number of shares outstanding. \\
12M Momentum & $\log P(t-20) - \log P(t-250)$: return over the last twelve
months, skipping the most recent month. \\
Euro & Sensitivity to the euro: same construction as 5Y Rates, with the
5-day moving average of the relative change of the euro--dollar rate. \\
Capitalisation & Number of shares outstanding times the price. \\
Sales & Quarterly sales to price ratio. \\
Dividend & Dividends per share over the last twelve months, divided by the
price. \\
Book & Book value to price ratio, from the last quarterly balance sheet. \\
Growth & Change of the quarterly net income with respect to the same
quarter one year earlier (the last report dated at least 304 days before),
divided by the capitalisation. \\
Leverage & Total debt to equity ratio, from the last quarterly balance
sheet. \\
Cash & Free cash flow of the last quarter, divided by the capitalisation. \\
Earning & Net income of the last quarter, divided by the capitalisation. \\
\bottomrule
\end{tabular}
\caption{Definitions of the fourteen characteristics. $P(t)$ is the price
on day $t$.}
\label{tab:chars}
\end{table}


\end{document}